\documentclass[aps,pra,reprint,twocolumn,floatfix,raggedbottom,noeprint,superscriptaddress,amsmath,amssymb]{revtex4-2}
\usepackage[english]{babel}
\usepackage{graphicx,times,microtype,bm,braket}
\usepackage{xcolor}
\definecolor{CitationBlue}{HTML}{205A9D}
\usepackage[colorlinks=true,citecolor=CitationBlue,linkcolor=black,urlcolor=black]{hyperref}

\newcommand{\NUAA}{College of Physics \& MIIT Key Laboratory of Aerospace Information Perception and Physics, Nanjing University of Aeronautics and Astronautics, Nanjing 211106, China}
\newcommand{\CM}{China Mobile (Suzhou) Software Technology Co., Ltd., Suzhou 215163, China}
\newcommand{\SIOM}{Shanghai Institute of Optics and Fine Mechanics, Chinese Academy of Sciences, Shanghai 201800, China}
\newcommand{\CROSSQ}{Center for the Cross-disciplinary Research of Space Science and Quantum-technologies (CROSS-Q), College of Physics, Nanjing University of Aeronautics and Astronautics, Nanjing 211106, China}
\newcommand{\NJU}{National Laboratory of Solid State Microstructures and School of Physics, Collaborative Innovation Center of Advanced Microstructures, Nanjing University, Nanjing 210093, China}

\begin{document}

\title{Engineering metrological resources through single-particle and collective spin nonlinearities}

\author{C.-Z. Cao}
\thanks{These authors contributed equally to this work.}
\affiliation{\NUAA}

\author{J.-Z. Han}
\thanks{These authors contributed equally to this work.}
\affiliation{\CM}

\author{M. Xiong}
\affiliation{\NJU}

\author{L. Wang}
\affiliation{\SIOM}

\author{J. Li}
\affiliation{\NUAA}
\affiliation{\CROSSQ}

\author{M. Xue}
\email[Contact author: ]{mxue@nuaa.edu.cn}
\affiliation{\NUAA}
\affiliation{\CROSSQ}

\author{Q. Liu}
\email[Contact author: ]{qiliu26@nju.edu.cn}
\affiliation{\NJU}

\author{X. Lv}
\email[Contact author: ]{xudonglv@siom.ac.cn}
\affiliation{\SIOM}
\date{\today}

\begin{abstract}
Collective spin nonlinearities provide a powerful means of generating metrologically useful quantum states. While uniform single-particle unitaries can only rotate the collective spin distribution of spin-$1/2$ ensembles, they can also reshape it in ensembles of higher spins. We exploit this additional degree of freedom to enhance quantum metrology without modifying the interatomic interaction. For states generated by collective one-axis twisting, nonlinear single-particle control can improve the phase sensitivity attainable with linear spin readout by suppressing transverse spin fluctuations, with little change in spin contrast or quantum Fisher information. For macroscopic cat-state preparation, encoding individual atoms in their extremal Zeeman sublevels increases the spacing between occupied magnetization values. At fixed maximum collective spin and coupling strength, the resulting enhancement of the twisting phase allows the same Ramsey parity fringe to be obtained with a shorter collective interaction time.
\end{abstract}

\maketitle

Collective spin nonlinearities generate many-body entanglement for quantum-enhanced metrology~\cite{Pezze2018Quantum}. Spin squeezing reduces transverse spin noise, as demonstrated in Bose--Einstein condensates~\cite{gross2010nonlinear,riedel2010atom}, optical cavities~\cite{Leroux2010Cavity,PedrozoPenafiel2020Entanglement,Greve2022Entanglement}, and tweezer arrays~\cite{Bornet2023Scalable,Eckner2023Clock}. In a macroscopic cat state, the two branches acquire a relative Ramsey phase proportional to their magnetization difference~\cite{Cao2024Clock}. To prepare such probes, one can engineer the interactions between atoms~\cite{Liu2011Transforming,Luo2025XYZ}.

The multilevel structure of each atom offers a complementary form of control. For spin $1/2$, any single-particle unitary is a rotation up to a global phase. Uniform rotations reorient the collective noise ellipse but leave its principal widths unchanged. For spin $f>1/2$, a phase quadratic in the spin projection $m$ can change these widths even for noninteracting atoms. Experiments have selectively driven nuclear spin transitions in $^{87}$Sr~\cite{Ahmed2025HighDimensional}, protected three-level superpositions in $^{9}$Be$^+$~\cite{Yuan2022Multilevel}, and prepared and read out 25 levels in $^{137}$Ba$^+$~\cite{Low2026Ba25}. Nonlinear control can squeeze individual spins~\cite{Fernholz2008SpinSqueezing,Yang2025QuantumLocking} or prepare superpositions of opposite spin projections~\cite{Chalopin2018QuantumEnhanced,Yang2025MinuteScale}. Combining single-particle control with measurement-induced squeezing~\cite{Kurucz2010Multilevel,Norris2012PRL} has improved the metrological gain in rubidium vapor~\cite{Zhang2025Cooperative}. Single-atom twisting echoes have also been proposed to enhance collective spin squeezing~\cite{Hu2026Enhancing}.

Here we keep the interatomic Hamiltonian fixed. Before a single pulse of collective one-axis twisting (OAT)~\cite{Kitagawa1993Squeezed}, uniform rotations and single-particle quadratic phases shape the magnetization distribution. After OAT, the same controls reshape collective fluctuations without changing interatomic entanglement. We use them to improve linear spin readout of squeezed states and to shorten the OAT pulse for cat-state preparation.

\begin{figure*}[!t]
\centering
\includegraphics[width=.98\textwidth]{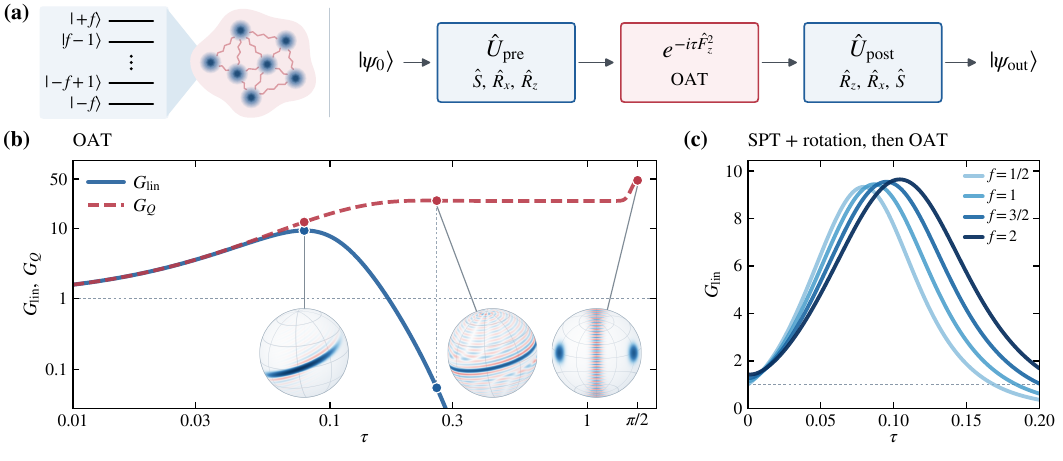}
\caption{\textbf{Combining single-particle control with OAT.}
(a) Multilevel atoms (left) and control circuit (right). 
The operations in each blue block constitute one layer of single-atom pulses. The red block denotes OAT.
(b) OAT alone gives identical dynamics for all four ensembles at $F=24$. 
The blue solid and red dashed curves show $G_{\rm lin}$ and $G_Q$, respectively. 
Spin Wigner distributions show squeezing, a non-Gaussian state, and a cat state (wider view).
(c) Identical single-particle twisting (SPT) and rotation pulses precede OAT for each $f$. Dashed gray lines mark the coherent spin state (CSS) gain.}
\label{fig:scheme}
\end{figure*}

\emph{A common reference for different spins.---}%
We consider $N$ spin-$f$ atoms with $2f+1$ Zeeman sublevels each [left panel of Fig.~\ref{fig:scheme}(a)]. Their collective spin $\hat{\mathbf F}=\sum_i\hat{\mathbf f}^{(i)}$ has maximum spin quantum number $F=Nf$. At fixed $F$, the Ramsey generator $\hat F_z$ spans $[-F,F]$ and the initial coherent spin state (CSS) $|\psi_0\rangle=|m_x=f\rangle^{\otimes N}$ has transverse variance $F/2$. Our reference is OAT alone ($\hbar=1$),
\begin{equation}
 \hat H_{\rm OAT}=\chi\hat F_z^2,\qquad
 \hat U_{\rm OAT}=e^{-i\tau\hat F_z^2},
 \label{eq:Hoat}
\end{equation}
wherein $\tau=\chi t_{\rm OAT}$.
Here $\chi$ is the coupling strength and $t_{\rm OAT}$ the pulse duration. Since $[\hat{\mathbf F}^2,\hat F_z^2]=0$, the CSS evolves within the maximum-spin sector. All ensembles with the same $F$ thus share the same collective dynamics. Figure~\ref{fig:scheme}(b) illustrates this for $F=24$ with $(f,N)=(1/2,48)$, $(1,24)$, $(3/2,16)$, and $(2,12)$.

% @metrics
For a polarized probe, the gain in inverse phase variance over the CSS with linear spin readout is the inverse Wineland parameter~\cite{Wineland1992SpinSqueezing},
\begin{equation}
 G_{\rm lin}=\xi_R^{-2}=
 \frac{|\langle\hat{\mathbf F}\rangle|^2}{2F\min_{\perp}(\Delta\hat F_{\perp})^2} .
 \label{eq:wp}
\end{equation}
The numerator is the squared peak signal slope, and the minimum is over directions transverse to the mean spin.
Eq.~\eqref{eq:wp} suggests a way to improve the available sensitivity: reduce the minimum transverse variance while retaining the mean spin.

For a pure probe $|\psi\rangle$, the quantum Fisher information (QFI) for a rotation about a unit vector $\mathbf n$ is $F_Q[\psi,\hat F_{\mathbf n}]=4(\Delta\hat F_{\mathbf n})^2$, where $\hat F_{\mathbf n}=\mathbf n\cdot\hat{\mathbf F}$.
The maximum gain in inverse phase variance over the CSS, optimized over both the rotation axis and the measurement, is given by~\cite{Pezze2018Quantum,Gessner2019Metrological}
\begin{equation}
    G_Q=\frac{F_Q^{\rm opt}}{2F}
    =\frac{4\lambda_{\max}(\Gamma)}{2F},
    \label{eq:qfi}
\end{equation}
where $\lambda_{\max}(\Gamma)$ is the largest eigenvalue of the 
collective-spin covariance matrix $\Gamma$, with elements 
$\Gamma_{ab}=\frac12\langle\{\delta\hat F_a,\delta\hat F_b\}\rangle$ 
and $\delta\hat F_a=\hat F_a-\langle\hat F_a\rangle$.
The separable-state bound for $G_Q$ is $2f$~\cite{Vitagliano2014Arbitrary},
both gains equal one for the CSS.

During early squeezing, $G_{\rm lin}$ closely tracks $G_Q$ [Fig.~\ref{fig:scheme}(b)]. As the distribution becomes non-Gaussian and wraps around the sphere, the mean spin shrinks and $G_{\rm lin}$ falls even as $G_Q$ grows. At the cat revival $\tau_0=\pi/2$, the mean spin vanishes but the axis-optimized QFI reaches $4F^2$~\cite{Agarwal1997AtomicCat}.

% @control
\emph{Controlling a single-atom phase.---}%
The OAT generator separates into single-atom and pair terms:
\begin{equation}
 \hat Q_z=\sum_i(\hat f_z^{(i)})^2,\qquad
 \hat F_z^2=\hat Q_z+2\sum_{i<j}\hat f_z^{(i)}\hat f_z^{(j)} .
 \label{eq:split}
\end{equation}
Varying $\tau$ changes both terms together. To tune the single-atom phase independently we apply a single-particle twisting (SPT) pulse of area $s$,
\begin{equation}
 \hat S(s)=e^{-is\hat Q_z}=\bigotimes_{i=1}^N e^{-is(\hat f_z^{(i)})^2} .
 \label{eq:Usq}
\end{equation}
For $f=1/2$, $\hat S(s)$ gives only a global phase. For $f=1$, it advances the phase of $m=0$ by $s$ relative to $m=\pm1$. This phase has been controlled with microwave pulses in a spinor condensate~\cite{Mao2023QuantumEnhanced} and with quadratic Zeeman evolution or detuned microwave pulses in a cavity~\cite{Cooper2024Graph}.
Tensor light shifts and rotations have also enabled spin-$3$ state preparation in cesium~\cite{Chaudhury2007Cs}. In principle, SPT and rotations about two nonparallel axes can prepare any pure state of a single spin $f$~\cite{Merkel2008Control,Gutman2024Universal}. Applied uniformly to the CSS, they leave the atoms in a product state.

To isolate the effect of input preparation, we apply the same unoptimized sequence $\hat R_x(-\pi/4)\hat S(\pi/24)$ before OAT for all four ensembles [Fig.~\ref{fig:scheme}(c)], with $\hat R_a(\alpha)=e^{-i\alpha\hat F_a}$. SPT leaves the $\hat F_z$ populations unchanged but can correlate $\hat F_y$ and $\hat F_z$. The rotation maps the fluctuations of $(\hat F_z-\hat F_y)/\sqrt{2}$ onto the twisting axis. For these pulses, increasing $f$ narrows the input distribution along $z$ and shifts the peak of $G_{\rm lin}$ to later times.

% @protocol
We therefore optimize $\tau$ jointly with the input preparation $\hat U_{\rm pre}$. A second block $\hat U_{\rm post}$ reshapes the fluctuations before the signal is applied:
\begin{equation}
 |\psi_{\rm out}(\tau)\rangle=\hat U_{\rm post}\,e^{-i\tau\hat F_z^2}\hat U_{\rm pre}|\psi_0\rangle .
 \label{eq:sequence}
\end{equation}
For squeezing we use the circuit in Fig.~\ref{fig:scheme}(a). Each blue block contains $L$ layers of single-atom pulses. Before OAT, a layer applies $\hat S$, $\hat R_x$, and $\hat R_z$ in that order. After OAT, the order is reversed and the angles are independent. The two $z$ rotations flanking OAT commute with it and combine into one, leaving $6L$ parameters including $\tau$.

Uniform pulses preserve permutation symmetry but can mix total-spin sectors. We retain all $\binom{N+2f}{2f}$ symmetric states and check selected spin moments independently using two-atom reduced states.

% @opt
\emph{Squeezing for linear spin readout.---}%
We maximize $G_{\rm lin}$ over the pulse sequence and optimize the OAT-only reference separately over time at the same $N$, $f$, and $\chi$.

\begin{figure}[!t]
\centering
\includegraphics[width=\columnwidth]{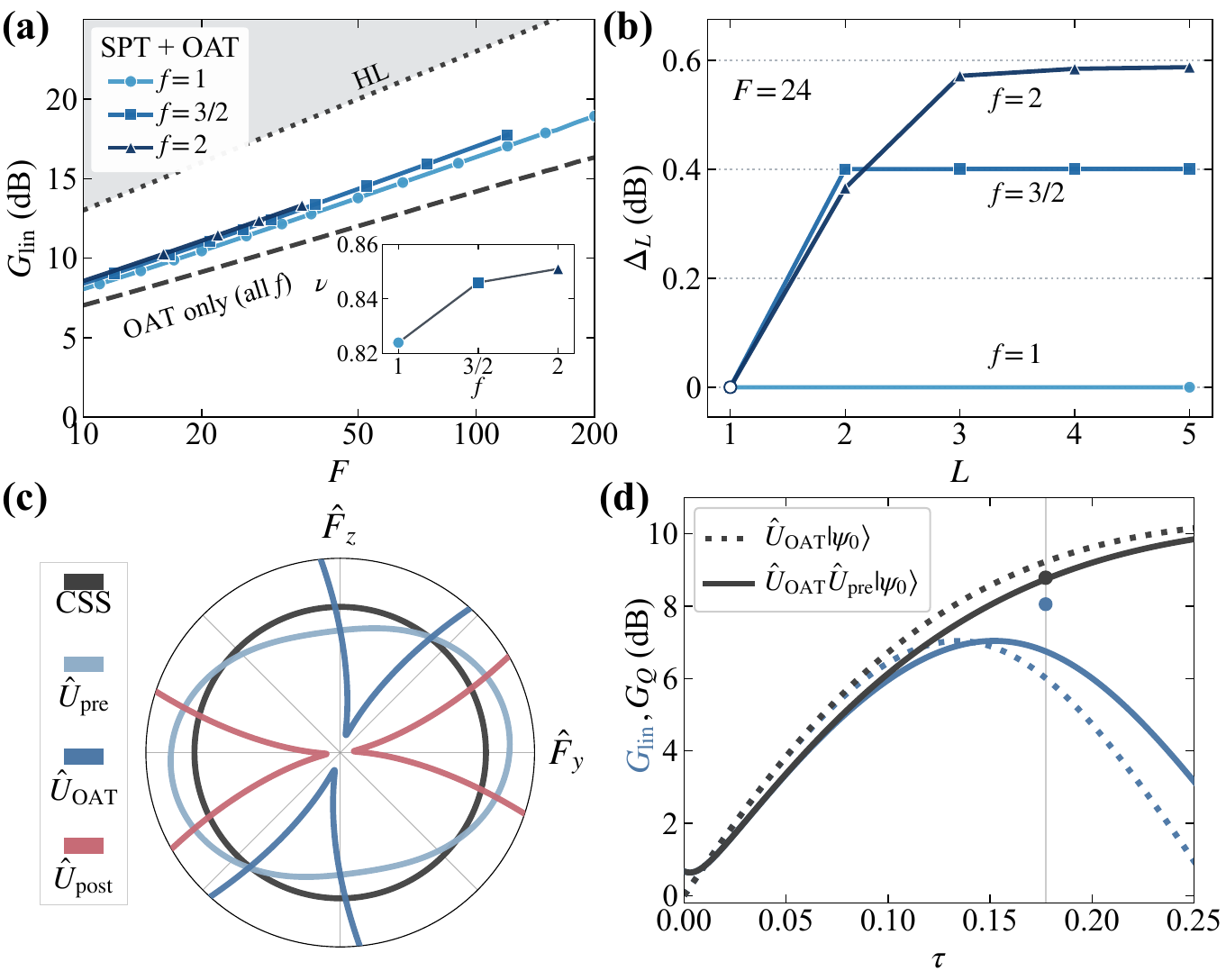}
\caption{\textbf{Single-particle control enhances linear spin readout.}
(a) Optimized linear gain, OAT alone for all $f$ (dashed), and the Heisenberg limit (HL) $G=2F$ (dotted). Inset: finite-range exponents $\nu$.
(b) Additional gain $\Delta_L=10\log_{10}[G_{\rm lin}(L)/G_{\rm lin}(1)]$ at $F=24$. The open point is common to all three spins.
% In (a,b), lines guide the eye.
(c) Transverse variance $V_\perp(\varphi)$ for $N=10$ spin-$1$ atoms. 
(d) $G_{\rm lin}$ (blue) and $G_Q$ (black) during OAT from the CSS (dotted) or the prepared input (solid) for the same atoms. Filled circles give $G_{\rm lin}$  and $G_Q$ after $\hat U_{\rm post}$.}
\label{fig:wp}
\end{figure}

Figure~\ref{fig:wp}(a) shows the optimal $G_{\rm lin}$ obtained by increasing the number of control layers $L$ until no further significant improvement is observed. 
For all three spins, single-particle control enhances the linear gain over OAT alone, with the advantage increasing with atom number. 
Fits to $\xi_R^2=\mu N^{-\nu}$ yield $\nu>0.8$ (inset), indicating a steeper scaling than the OAT-only scaling of $N^{-2/3}$ over the investigated range~\cite{Kitagawa1993Squeezed,Jin2009Generalized}.
At fixed $F=24$, a larger $f$ allows a higher optimal $G_{\rm lin}$ but requires more control 
layers to reach this optimum [Fig.~\ref{fig:wp}(b)]. 
While a single layer per side is sufficient for $f=1$, 
additional layers yield further improvements for $f=3/2$ 
and $f=2$.

% @fig2
% @readout
To trace the origin of the gain, we use one layer per side for $N=10$ spin-$1$ atoms. In Fig.~\ref{fig:wp}(c), the radius at angle $\varphi$ from the $y$ axis gives the transverse spin variance
\[
 V_\perp(\varphi)=\operatorname{Var}\!\left(\hat F_y\cos\varphi+\hat F_z\sin\varphi\right).
\]
The shortest radius gives the minimum variance in Eq.~\eqref{eq:wp}. The CSS gives a circle of radius $F/2$ (black). Preparation reduces the variance along $z$ (light blue), and OAT tilts the direction of minimum noise (dark blue).
Pre-squeezing along the twisting axis has also been exploited to enhance spin squeezing in dipolar Rydberg atom arrays, as a mechanism for mitigating non-Gaussian distortions during nonlinear spin dynamics~\cite{Bornet2023Scalable,Li2026Enhanced}.
The final block turns this direction toward $y$ and further lowers the minimum variance (red). Unlike a rotation, the quadratic phase mixes $\hat f_y$ with the quadrupole $\{\hat f_x,\hat f_z\}$~\cite{Cooper2024Graph}, changing the principal variances.

Figure~\ref{fig:wp}(d) compares the two gains during OAT evolution following the preparation $\hat U_{\rm pre}$(solid), with the CSS (dotted) as reference.
At the optimal OAT evolution time $\tau\approx 0.18$ (vertical line), the prepared state exhibits a higher $G_{\rm lin}$ but a lower $G_Q$ than the CSS input. 
Applying the post-control operation $\hat U_{\rm post}$ further increases $G_{\rm lin}$ (filled blue circle) while leaving $G_Q$ (filled black circle) nearly unchanged.
This indicates that $\hat U_{\rm post}$ reshapes the collective-spin fluctuation distribution, making a larger fraction of the available metrological gain accessible through linear spin readout.
The full sequence outperforms the separately optimized OAT peak by $1.02$~dB.
Unlike a readout echo~\cite{Colombo2022TimeReversal,Mao2023QuantumEnhanced}, the phase precedes the signal and requires no reversal of OAT.

\clubpenalty=10000\relax
\emph{A shorter collective pulse for the same Ramsey fringe.---}%
Since OAT from the CSS already reaches the maximum QFI at $\tau_0$, we now focus on shortening the collective pulse. For a signal rotation $e^{-i\theta\hat F_z}$~\cite{Cao2024Multiqubit,Finkelstein2024Universal}, we target the Greenberger--Horne--Zeilinger (GHZ) state
\begin{equation}
 |\mathrm{GHZ}_f\rangle=\frac{|{+}f\rangle_z^{\otimes N}+|{-}f\rangle_z^{\otimes N}}{\sqrt{2}} .
 \label{eq:cat}
\end{equation}
The final branch separation $2F$ fixes both $F_Q[\mathrm{GHZ}_f,\hat F_z]=4F^2$ and the relative Ramsey phase $2F\theta$. The preparation time, by contrast, depends on which magnetizations are occupied during OAT.

\begin{figure}%[!b]
\centering
\includegraphics[width=.995\columnwidth]{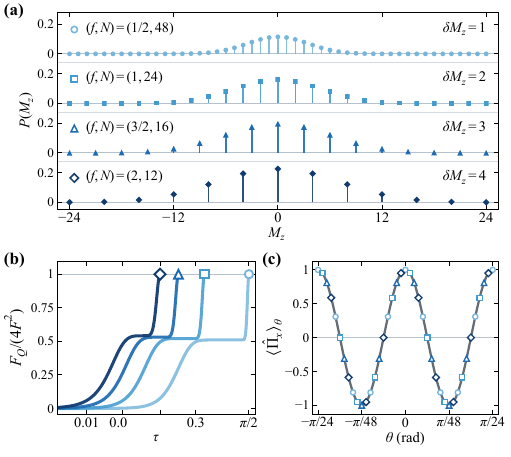}
\caption{\textbf{Larger $f$ shortens the collective pulse for the same Ramsey fringe at $F=24$.}
(a) Preparation sets the magnetization spacing to $\delta M_z=2f$ without shifting the endpoints $\pm F$.
(b) QFI for a $z$ rotation after the inverse preparation operation, normalized by $4F^2$. Markers indicate $\tau_{\rm cat}(f)$. The $f=1/2$ curve also applies to OAT from the CSS for all $f$ with a fixed rotation aligning the cat axis with $z$.
(c) Parity samples at interleaved angles follow $\cos(2F\theta)$ (gray line).}
\label{fig:qfi}
\end{figure}

Starting from $|{+}f\rangle_z$, we prepare each atom in $|\eta_+\rangle$, one of the two orthogonal states $|\eta_\pm\rangle=(|{+}f\rangle_z\pm|{-}f\rangle_z)/\sqrt{2}$.
This preparation can be achieved using a single SPT operation $\hat S(\pi/2)$ combined with appropriate spin rotations.
Such superpositions have been experimentally prepared in dysprosium and ytterbium~\cite{Chalopin2018QuantumEnhanced,Yang2025MinuteScale}.
With $k$ atoms in $|{-}f\rangle_z$, the magnetization and its probability are
\begin{equation}
 M_z=f(N-2k),\qquad P(M_z)=2^{-N}\binom Nk .
 \label{eq:spacing}
\end{equation}
At fixed $F$, this preparation changes the spacing between adjacent $M_z$ values from $1$ to $2f$, while keeping the endpoints at $\pm F$ [Fig.~\ref{fig:qfi}(a)].
Within this two-dimensional subspace,  $\hat F_z=2f\hat J_z$, where $\hat J_z$ sums $N$ effective spin-$1/2$ projections. The spacing enters the OAT phase quadratically:
\begin{equation}
 e^{-i\tau\hat F_z^2}=e^{-ia\hat J_z^2},
 \label{eq:encoded}
\end{equation}
where $a=4f^2\tau$.
Up to a global phase, the $k$th component acquires $e^{iaNk}e^{-iak^2}$. A $z$ rotation by $-aN/(2f)$ cancels the linear phase. At $a=\pi/2$, the remaining factor distinguishes even and odd $k$:
\[
 e^{-i\pi k^2/2}=\frac{e^{-i\pi/4}}{\sqrt{2}}\big[1+i(-1)^k\big].
\]
The factor $(-1)^k$ converts $|\eta_+\rangle^{\otimes N}$ into $|\eta_-\rangle^{\otimes N}$, giving $(|\eta_+\rangle^{\otimes N}+i|\eta_-\rangle^{\otimes N})/\sqrt{2}$. Thus $4f^2\tau=\pi/2$ yields
\begin{equation}
 \tau_{\rm cat}(f)=\frac{\tau_0}{(2f)^2}=\frac{\pi}{8f^2} .
 \label{eq:time}
\end{equation}
To map the two branches onto the extremal Zeeman states, 
we apply the inverse preparation operation to each atom, mapping $|\eta_\pm\rangle$ back to $|{\pm}f\rangle_z$ up to phase factors.
A $z$ rotation by $-\pi/(4F)$ then removes the relative phase $\pi/2$, yielding Eq.~\eqref{eq:cat}.

For each $f$ in Fig.~\ref{fig:qfi}(b), we keep the inverse preparation operation fixed as we vary $\tau$. We evaluate the QFI along $z$ rather than optimizing the axis as in Fig.~\ref{fig:scheme}(b). The four ensembles reach $4F^2$ at $\pi/2$, $\pi/8$, $\pi/18$, and $\pi/32$, respectively.

This QFI is insensitive to the relative branch phase.
We further verify the relative phase between the two branches through parity measurements.
After encoding the signal via $\hat R_z(\theta)=e^{-i\theta\hat F_z}$,
we measure the parity operator
$\hat\Pi_x=e^{i\pi(F-\hat F_x)}$, which exchanges the two branches of
$|\mathrm{GHZ}_f\rangle$, yielding
\begin{equation}
    \langle\hat\Pi_x\rangle_\theta=\cos(2F\theta).
    \label{eq:parity}
\end{equation}
An additional relative branch phase would shift the parity fringe.
All four ensembles reproduce the same fringe period, contrast, and phase
[Fig.~\ref{fig:qfi}(c)].
The probabilities $p_\pm=[1\pm\cos(2F\theta)]/2$ give classical Fisher
information $4F^2$ away from the extrema.
% This sensitivity is local because identifying the fringe requires prior information.
% }

\emph{Discussion and outlook.---}%
Our results illustrate how the multilevel structure of individual atoms can be exploited to improve phase sensitivity with linear spin readout or shorten the collective interaction time required for GHZ-state preparation. Both tunable cavity-mediated interactions~\cite{Davis2020TunableHeisenberg} and nonlinear single-particle control~\cite{Cooper2024Graph} have been demonstrated in spin-$1$ $^{87}$Rb, providing a natural setting for exploring their interplay.

Beyond OAT, nonlinear single-particle control could be combined with cavity-mediated spin exchange~\cite{Davis2019PhotonExchange,Xue2022CavitySpinMixing,Masson17cavity} or native dipolar interactions in large-spin atoms. The latter have been studied in spin-$3$ chromium~\cite{Lepoutre2019Cr} and spin-$19/2$ erbium, where tensor light shifts also enable rapid optical control of the single-particle quadratic term~\cite{Patscheider2020Er}. In two-dimensional dipolar arrays, the prediction of OAT-like squeezing at sufficiently weak quadratic shifts~\cite{Trifa2024Dipoles} suggests exploring whether subsequent single-particle control can further improve phase sensitivity. Recent demonstrations of dipolar squeezing in CaF arrays~\cite{Holland2026CaF} and coherent spin-$1$ dynamics in individual RbCs molecules~\cite{Hepworth2025RbCs} extend these prospects to polar molecules.

Neither single-particle nor collective nonlinearities are restricted to one-axis twisting. Two-axis countertwisting has recently been realized in individual spin qudits~\cite{Ritchie2026Nonlinear,Wilhelm2026SingleSpinTACT}, and its collective dynamics have been demonstrated at the mean-field level in an optical cavity~\cite{Luo2025XYZ}. These advances open a promising avenue for quantum-enhanced metrology by tailoring single-particle nonlinearities to the native many-body interactions of different quantum platforms.

% @note-added
\smallskip
\emph{Note added.---}%
While finalizing this manuscript, we became aware of a closely related study recently posted on arXiv~\cite{Ritchie2026Nonlinear}. It shows theoretically that combining single-ion nonlinearities with phonon-mediated interactions can accelerate the preparation of many-body probes for quantum metrology.

{\it Acknowledgments.}---
M. X. was supported by the National Natural Science Foundation of China (No.~12304543). X. L. was supported by the National Key R\&D Program of China (No. 2025YFF0515500) and the Shanghai Municipal Science and Technology Commission Strategic Frontier Special Project (No. 25DP2600100). J.-Z. H. was supported by the New Generation Artificial Intelligence - National Science and Technology Major Project (No. 2027ZD0134904), the Natural Science Foundation of Jiangsu Province (No. BK20250404), the Youth Science and Technology Talent Support Project of Jiangsu Province (No. JSTJ-2025-600), and the CCF-ArcLight Research Fund.

% @disclosure
\section*{AI Use Disclosure}
The authors developed the physical model, control scheme, and original numerical calculations. OpenAI Codex was used during revision for literature search, text editing, and figure preparation, and to assist in deriving and implementing verification checks against analytical and alternative numerical results. The authors retain full responsibility for the manuscript.

\bibliography{mybib}

\end{document}